\documentclass{appolb}
\usepackage{graphicx}
\usepackage{bm}
\usepackage{booktabs}
\usepackage{tikz}
\usepackage{adjustbox}
\usepackage{physics}
\usepackage{orcidlink}
\usepackage{comment}
\usetikzlibrary{patterns}
\usepackage{pgfplots}
\usepackage{float}
\usepackage{subcaption}
\usepackage{tikz-3dplot}
\usepackage[utf8]{inputenc}
\DeclareUnicodeCharacter{2212}{-}
\DeclareUnicodeCharacter{22C6}{*}
\DeclareUnicodeCharacter{00A0}{α}
\pgfplotsset{width=7cm, compat=1.18}

\Preprinttrue

\begin{document}

\title{Multilevel algorithms for Glueball Gravitational Form Factors%
\thanks{Presented at QCHS 2026}%
}
\author{
{
Lorenzo Barca\,\orcidlink{0000-0003-2944-2948} 
\address{Aix Marseille Univ, Universit\'e de Toulon, CNRS, CPT, Marseille, France}
\\[3mm]
{
Florian Hollants\,\orcidlink{0009-0005-4102-7343}
\address{Institut f\"ur Physik, Humboldt-Universit\"at zu Berlin, 10099 Berlin, Germany}
}
\\[3mm]
{
Sofie Martins\,\orcidlink{0000-0001-5428-8925}
\address{Institute of Physics, NAWI Graz, University of Graz, Universitätsplatz 5, 8010 Graz, Austria}
}
}
}

\maketitle
\begin{abstract}
Glueball gravitational form factors probe internal structure through
matrix elements of the energy-momentum tensor. Their lattice extraction
is limited by the poor signal-to-noise ratio of two- and three-point
functions. We study multilevel sampling for both glueball correlators
and present the first investigation of its efficiency for glueball
three-point functions.
\end{abstract}
  
\section{Introduction}
\tdplotsetmaincoords{116}{63}
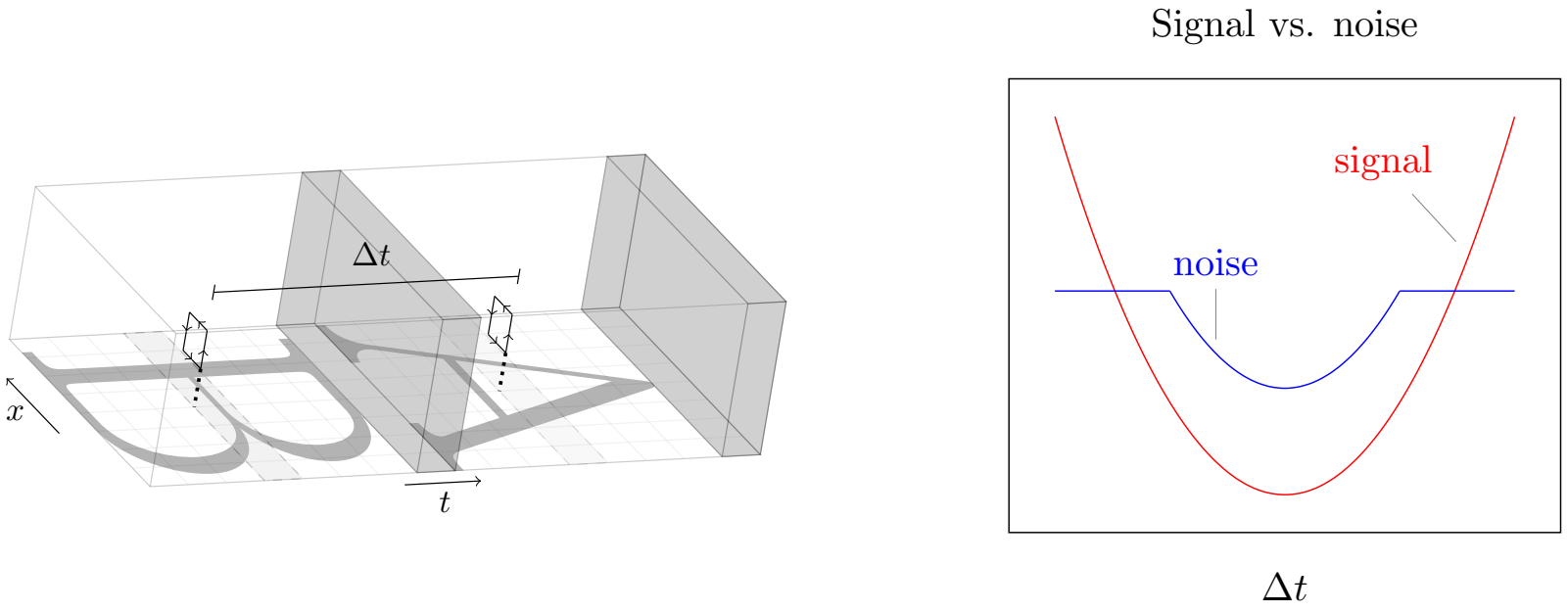
\begin{figure}
\begin{minipage}[t]{6.3cm}
\centering
\raisebox{6mm}{
\resizebox{!}{2.5cm}{
\begin{tikzpicture}[tdplot_main_coords,rotate=93]
\centering
\draw[opacity=0.2] (0,0,0) -- (4,0,0) -- (4,0,-8) -- (0,0,-8) -- (0,0,0);
\draw[lightgray, opacity=0.2] (0,0,-0.5) -- (4,0,-0.5);
\draw[lightgray, opacity=0.2] (0,0,-1) -- (4,0,-1);
\draw[lightgray, opacity=0.2] (0,0,-1.5) -- (4,0,-1.5);
\draw[lightgray, opacity=0.2] (0,0,-2) -- (4,0,-2);
\draw[lightgray, opacity=0.2] (0,0,-2.5) -- (4,0,-2.5);
\draw[lightgray, opacity=0.2] (0,0,-3) -- (4,0,-3);
\draw[lightgray, opacity=0.2] (0,0,-3.5) -- (4,0,-3.5);
\draw[lightgray, opacity=0.2] (0,0,-4) -- (4,0,-4);
\draw[lightgray, opacity=0.2] (0,0,-4.5) -- (4,0,-4.5);
\draw[lightgray, opacity=0.2] (0,0,-5) -- (4,0,-5);
\draw[lightgray, opacity=0.2] (0,0,-5.5) -- (4,0,-5.5);
\draw[lightgray, opacity=0.2] (0,0,-6) -- (4,0,-6);
\draw[lightgray, opacity=0.2] (0,0,-6.5) -- (4,0,-6.5);
\draw[lightgray, opacity=0.2] (0,0,-7) -- (4,0,-7);
\draw[lightgray, opacity=0.2] (0,0,-7.5) -- (4,0,-7.5);

\draw[lightgray, opacity=0.2] (0.5, 0,0) -- (0.5,0,-8);
\draw[lightgray, opacity=0.2] (1.0, 0,0) -- (1.0,0,-8);
\draw[lightgray, opacity=0.2] (1.5, 0,0) -- (1.5,0,-8);
\draw[lightgray, opacity=0.2] (2.0, 0,0) -- (2.0,0,-8);
\draw[lightgray, opacity=0.2] (2.5, 0,0) -- (2.5,0,-8);
\draw[lightgray, opacity=0.2] (3.0, 0,0) -- (3.0,0,-8);
\draw[lightgray, opacity=0.2] (3.5, 0,0) -- (3.5,0,-8);

\draw[->] (-0.3, 0, -3.2) -- (-0.3, 0, -4.2);
\node at (-0.8, 0, -3.5) {$t$};

\draw[->] (1.5, 0, 0.5) -- (3.0, 0, 0.5);
\node at (2.1, 0, 0.8) {$x$};

\draw[opacity=0.2] (0,0,0) -- (0,2,0) -- (0,2,-8) -- (0,0,-8);
\draw[opacity=0.2] (0,2,-8) -- (4,2,-8) -- (4,0,-8);
\draw[opacity=0.2] (4,2,-8) -- (4,2,0) -- (4,0,0);
\draw[opacity=0.2] (4,2,0) -- (0,2,0);

\begin{scope}[canvas is xz plane at y=1]
\node[transform shape,yscale=-5.85,xscale=-7,opacity=0.3] at (0,-0.67) {\Huge B};
\node[transform shape,yscale=-5.7,xscale=-7,opacity=0.3] at (0,-4.61) {\Huge A};
\end{scope}

\draw[fill=lightgray, dashed, opacity=0.2] (0,0,-1.5) -- (4,0,-1.5) -- (4,0,-2) -- (0,0,-2) -- (0,0,-1.5);
\draw[dotted,very thick] (2,0.5,-1.5) -- (2,0,-1.5);

\draw[->] (2,0.5,-5.5) -- (2,0.75,-5.5);
\draw (2,0.75,-5.5) -- (2,1.0,-5.5);

\draw[->] (2,1.0,-5.5) -- (2.25,1.0,-5.5);
\draw (2.25,1.0,-5.5) -- (2.5,1.0,-5.5);

\draw[->] (2.5,1.0,-5.5) -- (2.5,0.75,-5.5);
\draw (2.5,0.75,-5.5) -- (2.5,0.5,-5.5);

\draw[->] (2.5,0.5,-5.5) -- (2.25,0.5,-5.5);
\draw (2.25,0.5,-5.5) -- (2,0.5,-5.5);

\draw[fill=lightgray, dashed, opacity=0.1] (0,0,-5.5) -- (4,0,-5.5) -- (4,0,-6) -- (0,0,-6) -- (0,0,-5.5);
\draw[dotted,very thick] (2,0.5,-5.5) -- (2,0,-5.5);

\draw[fill=gray,opacity=0.2] (0,0,-8) -- (4,0,-8) -- (4,2,-8) -- (0,2,-8) -- (0,0,-8);
\draw[fill=gray,opacity=0.2] (0,2,-7.5) --(4,2,-7.5) -- (4,2,-8) -- (0,2,-8) -- (0,2,-7.5);
\draw[fill=gray,opacity=0.2] (0,0,-7.5) --(4,0,-7.5) -- (4,0,-8) -- (0,0,-8) -- (0,0,-7.5);
\draw[fill=gray,opacity=0.2] (0,0,-7.5) -- (0,0,-8) -- (0,2,-8) -- (0,2,-7.5) -- (0,0,-7.5);
\draw[fill=gray,opacity=0.2] (4,0,-7.5) -- (4,0,-8) -- (4,2,-8) -- (4,2,-7.5) -- (4,0,-7.5);
\draw[fill=gray,opacity=0.2] (0,0,-7.5) -- (4,0,-7.5) -- (4,2,-7.5) -- (0,2,-7.5) -- (0,0,-7.5);

\draw[fill=gray,opacity=0.2] (0,0,-4) -- (4,0,-4) -- (4,2,-4) -- (0,2,-4) -- (0,0,-4);
\draw[fill=gray,opacity=0.2] (0,2,-3.5) --(4,2,-3.5) -- (4,2,-4) -- (0,2,-4) -- (0,2,-3.5);
\draw[fill=gray,opacity=0.2] (0,0,-3.5) --(4,0,-3.5) -- (4,0,-4) -- (0,0,-4) -- (0,0,-3.5);
\draw[fill=gray,opacity=0.2] (0,0,-3.5) -- (0,0,-4) -- (0,2,-4) -- (0,2,-3.5) -- (0,0,-3.5);
\draw[fill=gray,opacity=0.2] (4,0,-3.5) -- (4,0,-4) -- (4,2,-4) -- (4,2,-3.5) -- (4,0,-3.5);
\draw[fill=gray,opacity=0.2] (0,0,-3.5) -- (4,0,-3.5) -- (4,2,-3.5) -- (0,2,-3.5) -- (0,0,-3.5);

\draw[->] (2,0.5,-1.5) -- (2,0.75,-1.5);
\draw (2,0.75,-1.5) -- (2,1.0,-1.5);

\draw[->] (2,1.0,-1.5) -- (2.25,1.0,-1.5);
\draw (2.25,1.0,-1.5) -- (2.5,1.0,-1.5);

\draw[->] (2.5,1.0,-1.5) -- (2.5,0.75,-1.5);
\draw (2.5,0.75,-1.5) -- (2.5,0.5,-1.5);

\draw[->] (2.5,0.5,-1.5) -- (2.25,0.5,-1.5);
\draw (2.25,0.5,-1.5) -- (2,0.5,-1.5);

\draw (2,1.6,-5.5) -- (2,1.4,-5.5);
\draw (2,1.5,-3.5) -- (2,1.5,-5.5); 
\draw (2,1.5,-1.5) -- (2,1.5,-3.5); 
\draw (2,1.6,-1.5) -- (2,1.4,-1.5);
\node at (2,1.9,-3.5) {$\Delta t$};

\end{tikzpicture}
}}
\end{minipage}%
\begin{minipage}[t]{6cm}
\centering
\resizebox{4cm}{!}{
\begin{tikzpicture}
\begin{axis}[
  scaled x ticks=false,
  scaled y ticks=false,
  xlabel={$\Delta t$},
  ylabel={},
  xticklabels=\empty,
  yticklabels=\empty,
  tick style={draw=none},
  title=Signal vs. noise,
]
\addplot[
    domain=0:12,
    samples=100,
    color=red,
] {cosh(0.1*(x-6))} node [pos=0.9,pin=110:{signal}]{};
\addplot[
    domain=0:3,
    samples=100,
    color=blue,
] {1.1} node [pos=0.2]{};
\addplot[
    domain=3:9,
    samples=100,
    color=blue,
] {cosh(0.1*(x-6))*(1.1/cosh(0.3))} node [pos=0.2,pin=90:{noise}]{};
\addplot[
    domain=9:12,
    samples=100,
    color=blue,
] {1.1} node [pos=0.2]{};
\end{axis}
\end{tikzpicture}}
\end{minipage}
\caption{An illustration on how multilevel algorithms decouple plaquette correlation functions on the lattice (left) and the effect on the signal and noise (right).}
\label{fig:mlillustration}
\end{figure}
The first lattice determination of the scalar glueball gravitational form factors (GFFs) was performed in pure $SU(3)$ gauge theory at a single volume and lattice spacing~\cite{Abbott:2025irb}. The GFFs are defined
through matrix elements of the energy-momentum tensor (EMT) and encode information about the glueball's internal structure. The calculation yielded a Breit-frame mass radius of $0.263(31)~\mathrm{fm}$, suggesting that the scalar glueball is more compact than other hadrons considered in that study.
A major obstacle to such studies is the exponential degradation of the signal-to-noise ratio (S/N), which already limits pure gauge theory simulations.
For a real, vacuum-subtracted zero-momentum glueball interpolator
$\widetilde G=G-\langle G\rangle$, the two-point function
$C_{\mathrm{2pt}}(t_s)=\langle \widetilde G(t_0+t_s){\widetilde G}^\dagger(t_0)\rangle$ decays as $e^{-m t_s}$, where $m$ is the glueball mass. 
The variance $\langle \left(\widetilde G(t_0+t_s){\widetilde G}^\dagger(t_0)\right)^2\rangle-C(t_s)^2$ approaches
$\langle\widetilde G^2\rangle^2$, so that S/N $\sim e^{-m t_s}$~\cite{Lepage:1989hd}.
The S/N is even more severe for GFF calculations, as they require
the computation of three-point functions
\begin{equation}
  C_{\mathrm{3pt}}(t_s,\tau)
  =
  \left\langle
    \widetilde G(t_0+t_s)\,
    T_R(t_0+\tau)\,
    {\widetilde G}^\dagger(t_0)
  \right\rangle ,
\end{equation}
where $T_R$ is a discretised representation of the EMT with zero momentum. Resolving the signal is
challenging because both $\tau$ and $t_s-\tau$ must be large to suppress
excited states~\cite{Barca:2025det}, while the variance contains a time-independent vacuum contribution from the squared source, sink, and EMT operators.
In Ref.~\cite{Abbott:2025irb}, the authors suppress ultraviolet fluctuations by smearing both the glueball interpolators and the EMT and used high statistics ($\mathcal{O}(20\times 10^6)$).

Here we use a local EMT discretisation and reduce statistical
fluctuations through multilevel sampling
~\cite{Barca:2024fpc,Barca:2025dca,Luscher:2001up,Parisi:1983hm,Meyer:2002cd}.
With the boundary fields fixed, the two-point estimator factorises
into independent subdomain averages when the operators lie in
different subdomains (Fig.~\ref{fig:mlillustration}). For three-point
functions, the position of the EMT insertion determines which
operators can be averaged independently. We study how the domain
decomposition and the allocation of updates across levels affect the
precision of the three-point functions used to extract
the EMT matrix elements.

\section{Results from lattice simulations}
We simulate a four-dimensional SU(3) Yang-Mills theory on a $V/a^4=40\times20^3$ lattice, using the Wilson plaquette action at $\beta=6.08$, corresponding to $a=0.0815~\rm fm$ using $r_0=0.5~\rm fm$~\cite{Necco:2001xg}. The glueball interpolating operators are constructed from $2\times 2$ Wilson plaquettes projected to the lattice irrep $A_1^{++}$, in which the gauge links are smoothed via APE smearing to reduce fluctuations and overlap with excited states~\cite{APE:1987ehd}; while we construct the EMT from the clover definition of the field-strength tensor~\cite{Abbott:2025irb}. We consider $N_0=40$ parent configurations and a total of $N_1=1000$ and $N_2=100$ local updates at the second and third levels, respectively.
\begin{figure}
\centering
\begin{minipage}[t]{0.9\linewidth}
\centering
\includegraphics[width=\linewidth]{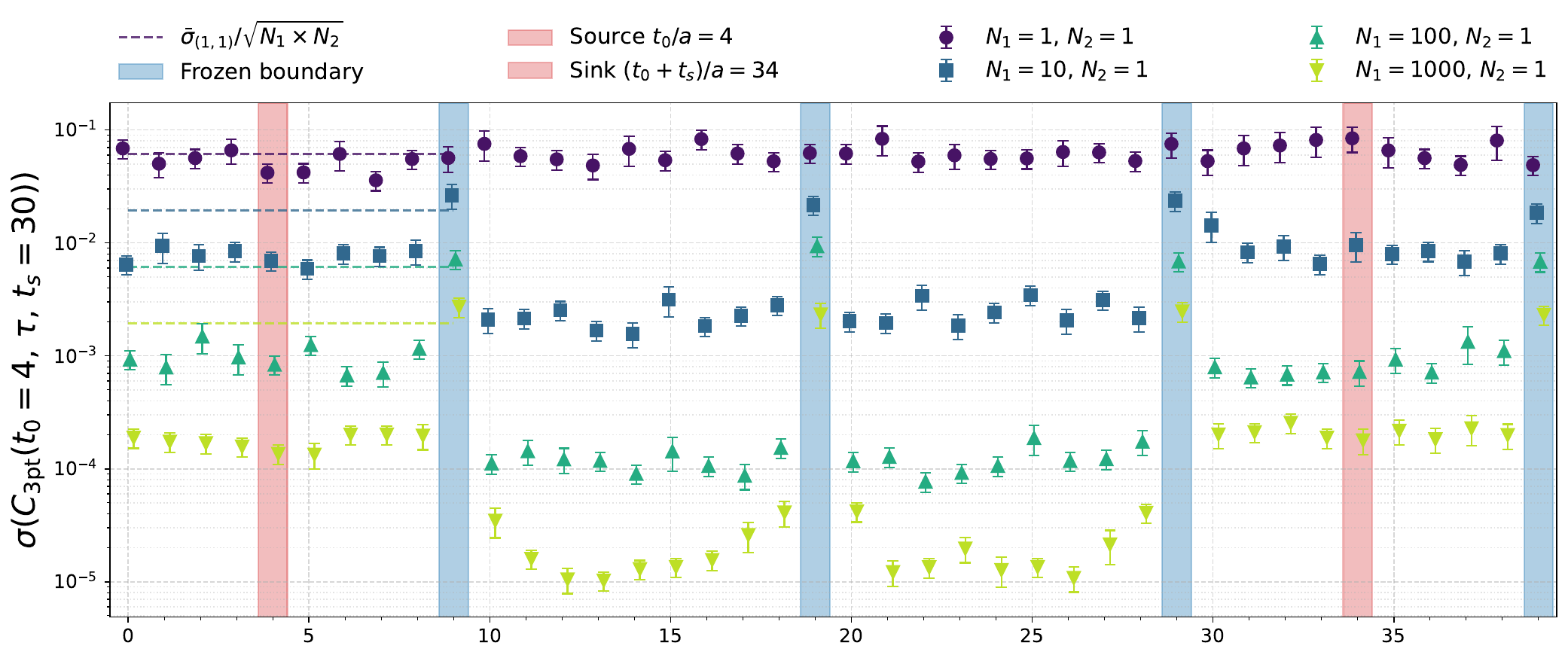}
\label{fig:twolevel}
\end{minipage}
\begin{minipage}[t]{0.9\linewidth}
\centering
\vspace{-5mm}
\includegraphics[width=\linewidth]{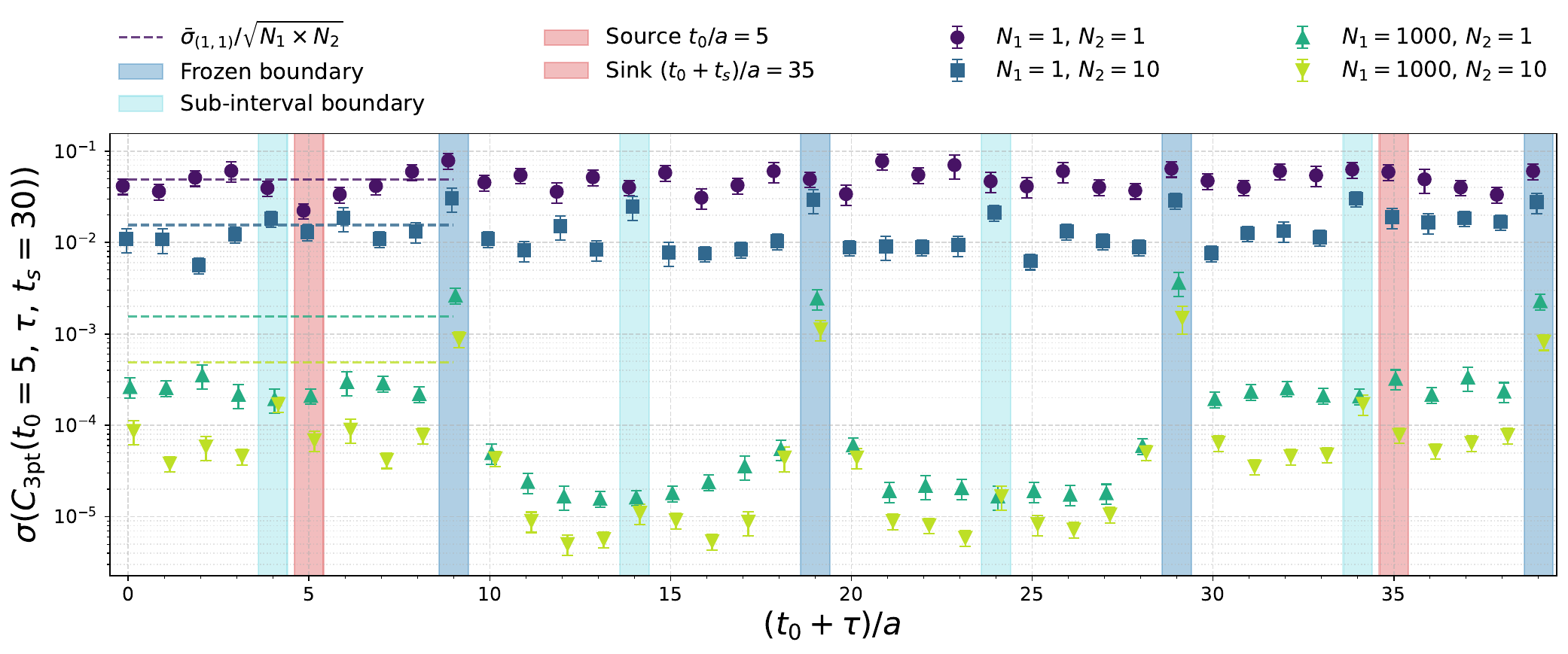}
\end{minipage}
\caption{Statistical errors of glueball three-point functions using two- (top) and three-level (bottom) sampling. Dark and light blue bands mark frozen boundaries at levels 2 and 3, respectively.}
\label{fig:threelevel}
\end{figure}
Figure~\ref{fig:threelevel} shows the three-point errors versus $\tau$
at fixed $t_0$ and $t_s$. Colours indicate the submeasurement counts
$N_1$ and $N_2$. The decomposition consists four dynamic regions at the first level, subdivided into two at the second level.

In the top panel, the source and sink are centred in different dynamical
regions. When the EMT shares a region with either operator, two-domain
integration yields nearly $1/N_1$ error scaling (black dashed lines).
With the EMT in a third region, as on insertion time slices 10a--18a,
the error drops by nearly $10^4$ for a $10^3$ increase in
submeasurements. Standard sampling would require about $10^8$ times
as many independent measurements for the same error reduction.
At sufficiently large separations, multilevel errors decrease faster
than the standard-sampling benchmark (red dashed lines) in all tested
setups. The third level further reduces errors (bottom panel), but
nearby boundaries cause saturation after only a few updates.

\section{Conclusion}
We investigate, for the first time, the use of two- and three-level sampling algorithms to compute glueball three-point functions needed to compute GFFs.
We show that, at the same cost, both two- and three-level algorithms are orders of magnitude more efficient than standard sampling in reducing statistical errors.
To understand the tuning of this algorithm, we have examined the distribution of the number of local updates on the different levels.
We find that two-level sampling performs very well and that adding a third level with three-domain integration further reduces statistical errors. At the third level, the error reduction saturates after fewer local updates, which we attribute to the proximity of the frozen boundaries~\cite{Barca:2024fpc}.
\section*{Acknowledgments}
We thank D.~Hackett, A.~Patella, D.~Pefkou and F.~Romero-López for useful discussions. This project is supported by the Austrian Science Fund FWF under grant number PAT6443923. We gratefully acknowledge computational resources provided on Hippo (DeiC Large Memory HPC / UCloud), managed by the eScience Center at the University of Southern Denmark. We thank DESY for providing computing time on the PAX cluster in Zeuthen. LB acknowledges support from the Agence Nationale de la Recherche (ANR) under Project No. ANR-23-CE31-0019 and the German Research Foundation (DFG) research unit FOR5269 “Future methods for studying confined gluons in QCD". 
We use generative AI and Grammarly to support coding and language revision.
\small 
\bibliographystyle{JHEP}
\bibliography{literature}

@article{Parisi:1983hm,
    author = "Parisi, G. and Petronzio, R. and Rapuano, F.",
    title = "{A Measurement of the String Tension Near the Continuum Limit}",
    reportNumber = "CERN-TH-3596",
    doi = "10.1016/0370-2693(83)90930-9",
    journal = "Phys. Lett. B",
    volume = "128",
    pages = "418--420",
    year = "1983"
}

@article{Necco:2001xg,
    author = "Necco, Silvia and Sommer, Rainer",
    title = "{The N(f) = 0 heavy quark potential from short to intermediate distances}",
    eprint = "hep-lat/0108008",
    archivePrefix = "arXiv",
    reportNumber = "DESY-01-095",
    doi = "10.1016/S0550-3213(01)00582-X",
    journal = "Nucl. Phys. B",
    volume = "622",
    pages = "328--346",
    year = "2002"
}

@article{Barca:2025dca,
    author = "Barca, Lorenzo and Schaefer, Stefan and Finkenrath, Jacob",
    title = "{Investigating a two-level algorithm for fermionic observables}",
    eprint = "2512.10644",
    archivePrefix = "arXiv",
    primaryClass = "hep-lat",
    reportNumber = "DESY-25-184, CERN-TH-2025-249",
    doi = "10.1103/grxd-71sk",
    journal = "Phys. Rev. D",
    volume = "113",
    number = "3",
    pages = "034505",
    year = "2026"
}

@article{APE:1987ehd,
    author = "Albanese, M. and others",
    collaboration = "APE",
    title = "{Glueball Masses and String Tension in Lattice QCD}",
    reportNumber = "ROM2F-87-014",
    doi = "10.1016/0370-2693(87)91160-9",
    journal = "Phys. Lett. B",
    volume = "192",
    pages = "163--169",
    year = "1987"
}

@article{Luscher:2001up,
    author = "Luscher, Martin and Weisz, Peter",
    title = "{Locality and exponential error reduction in numerical lattice gauge theory}",
    eprint = "hep-lat/0108014",
    archivePrefix = "arXiv",
    reportNumber = "CERN-TH-2001-208, UT-CCP-P-110, MPI-PHT-2001-25",
    doi = "10.1088/1126-6708/2001/09/010",
    journal = "JHEP",
    volume = "09",
    pages = "010",
    year = "2001"
}

@article{Meyer:2002cd,
    author = "Meyer, Harvey B.",
    title = "{Locality and statistical error reduction on correlation functions}",
    eprint = "hep-lat/0209145",
    archivePrefix = "arXiv",
    doi = "10.1088/1126-6708/2003/01/048",
    journal = "JHEP",
    volume = "01",
    pages = "048",
    year = "2003"
}

@inproceedings{Lepage:1989hd,
    author = "Lepage, G. Peter",
    title = "{The Analysis of Algorithms for Lattice Field Theory}",
    booktitle = "{Theoretical Advanced Study Institute in Elementary Particle Physics}",
    reportNumber = "CLNS-89-971",
    month = "6",
    year = "1989"
}

@article{Barca:2025det,
    author = "Barca, Lorenzo",
    title = "{Current-enhanced excited states in lattice QCD three-point functions}",
    eprint = "2508.09006",
    archivePrefix = "arXiv",
    primaryClass = "hep-lat",
    reportNumber = "DESY-25-115",
    doi = "10.1103/69yc-d74z",
    journal = "Phys. Rev. D",
    volume = "112",
    number = "9",
    pages = "L091503",
    year = "2025"
}

@article{Barca:2024fpc,
    author = "Barca, Lorenzo and Schaefer, Stefan and Knechtli, Francesco and Urrea-Ni{\~n}o, Juan Andr{\'e}s and Martins, Sofie and Peardon, Michael",
    title = "{Exponential error reduction for glueball calculations using a two-level algorithm in pure gauge theory}",
    eprint = "2406.12656",
    archivePrefix = "arXiv",
    primaryClass = "hep-lat",
    reportNumber = "DESY-24-089",
    doi = "10.1103/PhysRevD.110.054515",
    journal = "Phys. Rev. D",
    volume = "110",
    number = "5",
    pages = "054515",
    year = "2024"
}

@article{Abbott:2025irb,
    author = "Abbott, Ryan and Hackett, Daniel C. and Pefkou, Dimitra A. and Romero-L{\'o}pez, Fernando and Shanahan, Phiala E.",
    title = "{Lattice Evidence That Scalar Glueballs are Small}",
    eprint = "2508.21821",
    archivePrefix = "arXiv",
    primaryClass = "hep-lat",
    reportNumber = "MIT-CTP/5907, FERMILAB-PUB-25-0621-T, INT-PUB-25-021",
    doi = "10.1103/67xg-qxhz",
    journal = "Phys. Rev. Lett.",
    volume = "136",
    number = "4",
    pages = "041901",
    year = "2026"
}

\end{document}